\documentclass[11pt,a4paper]{article}
\usepackage[T1]{fontenc}
\usepackage[utf8]{inputenc}
\usepackage{lmodern}
\usepackage[margin=1in]{geometry}
\usepackage{microtype}
\usepackage{amsmath,amssymb,mathtools}
\usepackage{graphicx}
\usepackage{booktabs,array,tabularx,multirow}
\usepackage{xcolor}
\usepackage{listings}
\usepackage{enumitem}
\usepackage{comment}
\usepackage{authblk}
\usepackage[numbers,sort&compress]{natbib}
\usepackage[hidelinks]{hyperref}
\usepackage{url}
\newcommand{\repo}{\url{https://github.com/hdmrlib/HDMRLib}}
\newcommand{\pkg}{HDMRLib}

\title{HDMRLib: Design and Evaluation of a Multi-Backend Python Library for Functional Tensor Decomposition}
\author[1]{Pinar Yalcin Guler}
\author[1]{Bugra Eyidogan}
\author[1]{Muhammed Enis Sen}
\author[1]{Suha Tuna}
\affil[1]{Informatics Institute, Istanbul Technical University, ITU Ayazaga Campus, 34469 Maslak, Istanbul, Turkiye}
\date{December 2026}
\begin{document}
\maketitle
\begin{abstract}
High Dimensional Model Representation (HDMR) and Enhanced Multivariance Products Representation (EMPR) decompose a multidimensional array into components associated with subsets of its modes, yet, to our knowledge, no Python library has provided both. We present \pkg, an open-source Python library that implements tensor-oriented HDMR and EMPR behind a common interface for NumPy, PyTorch, and TensorFlow, and we describe its backend dispatch, component construction, and reconstruction. The evaluation addresses two questions: whether reconstructions agree across five backend--device configurations, and how execution time and memory scale with tensor size and order. Across 324 non-reference reconstruction comparisons, PyTorch and TensorFlow on CPU and GPU agreed with the NumPy CPU reference to a maximum relative difference of $1.5\times10^{-15}$. All 60 analytical reconstruction checks passed, and the repository test suite reached 100\% statement coverage when executed with both optional backends. Under synchronized, phase-level timing on a single GPU, end-to-end execution was approximately 4--8 times faster than NumPy CPU for third-order tensors from $200^3$ to $500^3$ and approximately 20--22 times faster for $40^5$, whereas the smallest tensors ran fastest on NumPy CPU. For large workloads, device-to-host transfer accounted for up to two thirds of PyTorch GPU time, and eager component construction increased memory demand and limited the feasible tensor sizes. These findings suggest that order-restricted component construction and on-device workflows are promising directions for improving the scalability of such libraries. Scripts and raw measurements are archived on Zenodo (DOI: \url{https://doi.org/10.5281/zenodo.24561561}).
\end{abstract}
\par\vspace{0.9em}
\noindent\textbf{Corresponding author:} Bugra Eyidogan, Informatics Institute, Istanbul Technical University, ITU Ayazaga Campus, 34469 Maslak, Istanbul, Turkiye. Email: \href{mailto:eyidogan15@itu.edu.tr}{eyidogan15@itu.edu.tr}.\par
\noindent\textit{Equal contribution:} The first three authors contributed equally.\par
{\raggedright\noindent\textbf{Author e-mails:} \texttt{yalcinp15@itu.edu.tr};
\texttt{eyidogan15@itu.edu.tr}; \texttt{senm21@itu.edu.tr};
\texttt{suhatuna@itu.edu.tr}.\par}
\noindent\textbf{Software:} \repo\ (MIT license); documented at
\url{https://hdmrlib.github.io/HDMRLib/}.\par
\noindent\textbf{Evaluated repository snapshot:}
\href{https://github.com/hdmrlib/HDMRLib/commit/1566d5012bb0e06de447beb1fca16c780f0766fb}{\texttt{1566d5012bb0}} (5 November 2026).\par
\noindent\textbf{Software release:} version 1.0.1 (\href{https://github.com/hdmrlib/HDMRLib/releases/tag/v1.0.1}{GitHub release}, commit \href{https://github.com/hdmrlib/HDMRLib/commit/556045ae85def0bf84ec72a7d8b2fcde1e532877}{\texttt{556045ae85de}}; \url{https://pypi.org/project/hdmrlib/1.0.1/}).\par

\section{Introduction}
Many scientific datasets are naturally stored as multidimensional arrays, and analysts often need to know how much of the data is explained by individual dimensions and by their interactions. High Dimensional Model Representation (HDMR) and its extensions answer this question by splitting a function or array into components associated with subsets of variables~\citep{rabitz1999_hdmr_foundations,bastian2018_hdmr_glassbox,tuna2022_wavelet_hdmr_hyperspectral,tuna2023_gene_teams_hdm,ziehn2009_gui_hdmr}. Principal Component Analysis (PCA), CANDECOMP/PARAFAC (CP), and Tucker decomposition are widely used, but they pursue different objectives from the explicit mode-interaction decomposition of HDMR.

Sobol~\citep{sobol1993sensitivity} analyzed functional decompositions for sensitivity estimation, while HDMR provides a related hierarchical framework for decomposing multivariable functions. Building on earlier functional representation results such as Kolmogorov's superposition theorem~\citep{kolmogorov1963superposition}, HDMR expresses a function through a hierarchical expansion of individual variables, pairwise interactions, and higher-order relations, which supports the analysis of variable importance. Following the general framework of Rabitz and Alis~\citep{rabitz1999_hdmr_foundations}, subsequent work introduced practical random-sampling formulations for constructing component functions~\citep{li2002_rshdmr_component_functions}, established orthogonality properties of different-order component functions~\citep{li2006_rs_hdmr_orthogonality}, and developed regularized RS-HDMR formulations~\citep{li2007_rshdmr_regularized}. Enhanced Multivariance Products Representation (EMPR) extends HDMR by introducing support (reference) functions and their associated support vectors, which can improve truncation quality. Tunga and Demiralp reported improved truncated approximations for coupled structures with EMPR~\citep{tunga2010_empr}; the gain depends on the choice of supports and on the data.

HDMR and EMPR have also been used for signal and data processing tasks such as lossy compression, denoising, and feature extraction. Their hierarchical structure permits low-order reconstruction and inspection of individual components. These techniques have been applied to a wide range of computational models, including hydrological and hydroclimate modeling, and to the prediction and optimization of complex engineering systems such as supercritical water gasification~\citep{li2023_hdmr_swgs_ptes}. Examples include hyperspectral image compression and reconstruction~\citep{tuna2020_iterative_empr}, support-optimized and wavelet-based feature extraction in high dimensional spectral data~\citep{sen2025_empr_support_optimization,tuna2022_wavelet_hdmr_hyperspectral}, genomic network analysis~\citep{tuna2023_gene_teams_hdm}, deep learning driven agricultural disease detection~\citep{topal2024_deepempr_coffee_leaf}, and image denoising via HDMR based filtering~\citep{kacar2024_hdmr_median_filter}. In interpretable machine learning, HDMR has been used as a glass-box functional decomposition that maps complex data into lower dimensional, explainable manifolds~\citep{bastian2018_hdmr_glassbox,zhang2021_local_interpretation_hdmr}. 

Despite these applications, open-source implementations of HDMR and EMPR are scarce. While tensor decompositions benefit from mature libraries such as TensorLy~\citep{kossaifi2019_tensorly}, existing HDMR/EMPR implementations are scattered across open MATLAB-based toolboxes~\citep{vrugt2022_hdmr_matlab_toolboxes}, GUI-based sensitivity analysis software such as GUI--HDMR~\citep{ziehn2009_gui_hdmr} and SobolGSA~\citep{kucherenko2025_sobolgsa}, or specialized research software including RS-HDMR-GPR~\citep{ren2022_rshdmr_gpr} and limited EMPR implementations for multiway arrays in Julia~\citep{gozukirmizi2025_empr_multiway}. In Python, SALib provides sample-based HDMR estimators for global sensitivity analysis~\citep{iwanaga2022_salib}, including a variant named Enhanced HDMR that is unrelated to EMPR; these estimators fit surrogate models to input--output samples rather than decomposing a given multidimensional array. HDMRLib implements both methods in a single Python package. Its NumPy, PyTorch and TensorFlow backends, with optional GPU execution, target the wider scientific Python community; Section~\ref{sec:results} examines the scalability limits.

This paper contributes software rather than new theory. We describe and evaluate the main implementation choices: selecting an implementation backend, representing component subsets consistently, performing repeated contractions and reconstructions, and handling numerical portability across CPU and GPU environments. These choices determine whether backends agree numerically, how much memory is used, and how much work is done before a reconstruction is requested. Studies of scientific software stacks and GPU frameworks report such implementation details together with reproducible benchmarks \citep{droge2023eessi,richmond2023flame,arauj2023nas}, and we follow that practice.

\pkg{} is distributed with documentation, examples and a test suite \citep{hdmrlib_repo_2026}. This paper makes four contributions:
\begin{enumerate}[leftmargin=*]
\item A description of the software architecture, public API, tensor component representation, backend-dispatch mechanism, and implementation choices of the released code.
\item A verification protocol for cross-backend numerical agreement covering five backend--device configurations (NumPy CPU, PyTorch CPU/GPU, TensorFlow CPU/GPU), analytical low-order reconstruction checks, and a combined test-coverage measurement across optional backends.
\item A synchronized single-GPU timing study that separates framework effects from device effects, reports initialization, reconstruction and device-to-host phases with per-trial dispersion and peak memory, and quantifies memory and data-transfer overheads.
\item A discussion of software-design trade-offs, especially eager component construction, device placement, and globally configured backend selection.
\end{enumerate}

\section{Background and Related Software}
\subsection{HDMR and EMPR in array-based workflows}
\label{subsec:array_methods}
For a function $f$ of $d$ variables, HDMR is the hierarchical expansion~\citep{rabitz1999_hdmr_foundations}
\begin{equation}\label{eq:hdmr_expansion}
f(x_1,\ldots,x_d)=f_0+\sum_{i=1}^{d}f_i(x_i)+\sum_{1\le i<j\le d}f_{ij}(x_i,x_j)+\cdots+f_{12\cdots d}(x_1,\ldots,x_d),
\end{equation}
where $f_0$ is a constant, each $f_i$ describes the individual effect of variable $x_i$, each $f_{ij}$ describes a pairwise interaction, and the higher-order terms describe the remaining interactions. Truncating Eq.~\eqref{eq:hdmr_expansion} after the terms with $q$ variables gives an approximation of interaction order $q$. EMPR has the same hierarchical structure, but multiplies each term by support functions of the variables it omits~\citep{tunga2010_empr}.

HDMRLib implements tensor-oriented variants of both methods, in which the variables become the modes of a $d$-way array and each term becomes a component array indexed by a subset of modes. A reconstruction of interaction order $q$ retains only
components indexed by subsets of size at most $q$. Appendix~\ref{app:math_form}
defines the contractions, support-vector extensions, and recursive component
construction implemented by the software.

In HDMRLib, both implementations use support vectors, and the distinction between them lies in the contraction coefficients. HDMR combines a mode-specific weight vector with its support
vector during contraction; EMPR contracts with a support vector multiplied
by the scalar factor $1/k_j$ for mode length $k_j$. In both implementations,
the support vectors (without additional weight factors) extend component
arrays over omitted modes during reconstruction; see
Eqs.~\eqref{eq:HDMR_tensor} and~\eqref{eq:EMPR_tensor}.

The exact full-order reconstruction is a consequence of recursive residual
construction. It does not, by itself, imply orthogonality of the components,
accuracy of a low-order truncation, or equivalence to variance-based Sobol
indices. The current EMPR implementation offers predefined or user-supplied
supports but does not optimize them iteratively.

\subsection{Relationship to existing tools}
Existing software addresses related but distinct decomposition tasks. TensorLy provides tensor factorization methods such as CP and Tucker decomposition behind interchangeable numerical backends \citep{kossaifi2019_tensorly}; HDMRLib adopts a similar multi-backend design but constructs components associated with subsets of tensor modes. GUI--HDMR and related HDMR toolboxes emphasize functional decomposition and sensitivity-analysis workflows \citep{ziehn2009_gui_hdmr,vrugt2022_hdmr_matlab_toolboxes}, and RS-HDMR-GPR focuses on surrogate-modeling workflows \citep{ren2022_rshdmr_gpr}, as do the sample-based HDMR estimators in SALib \citep{iwanaga2022_salib}. In contrast, HDMRLib decomposes a given dense array directly rather than fitting a model to input--output samples. Consequently, the present evaluation compares implementations of the same decomposition methods rather than approximation accuracy across methods with different objectives.

Several studies in \emph{Software: Practice and Experience} combine software design with systematic measurement. EESSI describes the design of a portable, optimized scientific software stack \citep{droge2023eessi}; FLAME GPU 2 explains GPU software architecture and performance trade-offs \citep{richmond2023flame}; and the NAS CUDA benchmark study connects implementation decisions to measured performance \citep{arauj2023nas}. The same approach is followed here: design is described, and correctness, runtime and memory are evaluated separately.

\section{Software Architecture and Implementation}\label{sec:implementation}
\subsection{Functional overview}
\begin{figure}[tbp]
    \centering
    \includegraphics[width=1.0\linewidth]{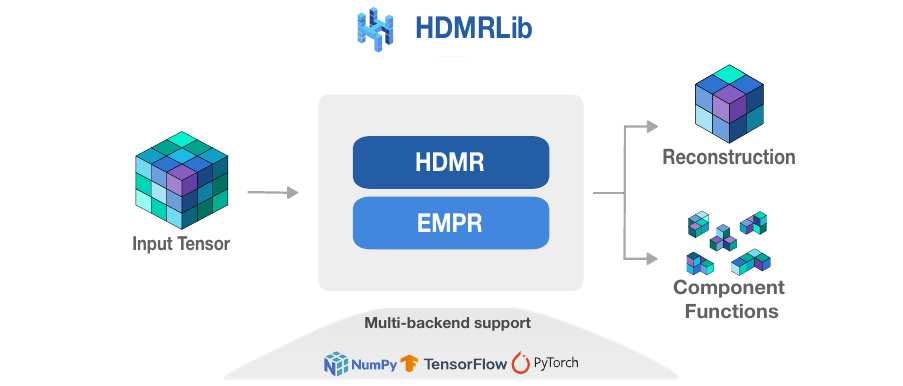}
    \caption{Conceptual HDMRLib workflow. An input tensor is processed using
    HDMR or EMPR, and the resulting components can be inspected or used for
    lower-order reconstruction. NumPy, PyTorch, and TensorFlow are supported
    through a common Python interface. The schematic shows the available
    operations rather than their internal execution order; the evaluated
    implementation constructs the component hierarchy eagerly at initialization.}
    \label{fig:hdmrlib-workflow}
\end{figure}

HDMRLib is a Python package for the decomposition, component inspection, and lower-order reconstruction of dense multidimensional arrays using HDMR and EMPR. Its public interface delegates model construction to backend-specific implementations for NumPy, PyTorch, and TensorFlow. The mathematical operations are implemented separately within those backends; the library does not rely on a single backend-independent numerical kernel. The conceptual workflow is illustrated in Fig.~\ref{fig:hdmrlib-workflow}; the public API and component-construction behavior are detailed below.

Model initialization computes the hierarchical component collection, while \texttt{reconstruct()} assembles an approximation using components up to the requested interaction order. The package also provides a norm-based component-effect utility for exploratory inspection. Its relation to Sobol indices is discussed in Section~\ref{sec:discussion}.

\subsection{Module organization and public interface}
The top-level package exposes the \texttt{HDMR} and \texttt{EMPR} classes. Each stores the input tensor and a default reconstruction order, obtains the selected backend implementation, and provides \texttt{components()} and \texttt{reconstruct()} methods. The \texttt{components()} method returns a dictionary with string keys such as \texttt{g\_0}, \texttt{g\_1}, and \texttt{g\_1,2}; these keys encode the component's participating modes using one-based indices. The \texttt{reconstruct(order=q)} method overrides the model's default reconstruction order without re-running initialization.

Backend selection is performed using \texttt{set\_backend()}, \texttt{get\_backend()}, and\linebreak[2] \path{available_backends()}. The names \texttt{numpy}, \texttt{torch}, and \texttt{tensorflow} identify the registered implementations; \texttt{tf} is also accepted as an alias for \texttt{tensorflow}. An unavailable optional backend raises an informative error rather than silently substituting another backend. The following code example illustrates the public API using a seeded, three-mode tensor.

\par\medskip\noindent\begin{minipage}{\linewidth}
\begin{lstlisting}[language=Python,caption={Public API example using a fixed input and the NumPy backend. Component keys are strings such as \texttt{g\_1}.},label={lst:api}]
import numpy as np
from hdmrlib import HDMR, EMPR, set_backend
from hdmrlib.metrics import mean_squared_error

X = np.random.default_rng(42).random((16, 16, 16))
set_backend("numpy")

hdmr = HDMR(X, order=2, weight="avg", supports="ones")
first_mode = hdmr.components()["g_1"]
X_hdmr = hdmr.reconstruct(order=2)
hdmr_mse = mean_squared_error(X, X_hdmr)

empr = EMPR(X, order=2, supports="das")
X_empr = empr.reconstruct(order=2)
empr_mse = mean_squared_error(X, X_empr)
\end{lstlisting}
\end{minipage}\par\medskip

\subsection{Backend abstraction and device placement}
The \texttt{backends} module implements the abstract \texttt{BaseBackend} factory interface. Its methods \texttt{get\_hdmr\_model()} and \texttt{get\_empr\_model()} construct the corresponding models. The NumPy, PyTorch, and TensorFlow implementations supply backend-specific HDMR and EMPR models and carry out tensor contractions, component assembly, and reconstruction using their respective numerical operations. The same front-end calls are therefore available across the three implementations, but performance and device behavior depend on the selected backend.

A module-level selector stores one active backend for the Python process. Calling \texttt{set\_backend()} changes the implementation used for subsequently constructed models; it does not migrate already-created models. The evaluated version does not offer an independent backend selector for each model instance.

NumPy operates on CPU arrays. The PyTorch adapter chooses CUDA when available and otherwise uses the CPU; the TensorFlow adapter detects available GPUs and requests memory growth where possible, while operation placement follows TensorFlow's runtime. The implementations convert input arrays to \texttt{float64} representations. Conversion, allocation, and CPU--GPU transfer may therefore influence end-to-end measurements. The code provides no explicit multi-GPU partitioning or distributed execution.

\subsection{Component construction and reconstruction}
For a tensor with $d$ modes, the implementation enumerates subsets of mode indices, computes contractions along omitted modes, subtracts previously constructed lower-order contributions, and stores components in an in-memory dictionary. Backend implementations use tensor contraction and axis-reordering operations to reconstruct components in the full tensor shape. The HDMR and EMPR variants differ in their contraction coefficients, as detailed in Appendix~\ref{app:math_form}.

An important design choice is \emph{eager} component construction: the model constructor initiates construction of the full component hierarchy, even when the caller has specified \texttt{order=2}. The \texttt{order} argument determines the default truncation order for reconstruction, not the amount of decomposition performed at initialization. Consequently, low-order reconstruction does not avoid the initialization and storage cost of higher-order components.

An order-$d$ tensor has $2^d-1$ non-empty mode subsets, whereas a construction limited to interaction order $q$ would involve only $\sum_{k=1}^{q}\binom{d}{k}$ non-empty subsets. These counts are not runtime or memory estimates, because component sizes and contraction costs depend on the subset and the input shape. The consequences for measured time and memory are considered in the evaluation design (Section~\ref{sec:method}).

\subsection{Weight and support configuration}
For HDMR, the implementation offers \texttt{avg}, \texttt{gaussian}, \texttt{chebyshev}, and \texttt{custom} weight modes, with \texttt{average} also accepted as a uniform-weight alias. Available support configurations are \texttt{ones}, \texttt{das} (directionally averaged supports), and \texttt{custom}. The DAS choice obtains one support vector per mode by averaging the input tensor over the other modes. EMPR offers \texttt{ones}, \texttt{das}, or user-supplied supports, with per-mode scalar factors $1/k_j$ in its contractions.

Generated Gaussian and Chebyshev-derived weights are rescaled using an $\ell_2$ norm and the corresponding mode length; arbitrary custom weights are not generally normalized by the library. As a result, the weights need not be nonnegative or have unit $\ell_1$ norm. The code initializes or accepts support vectors but does not learn or optimize them. Appendix~\ref{app:math_form} gives the corresponding formulas.

\subsection{Software availability, quality assurance, and deployment}
HDMRLib can be installed with pip and comes with examples and public documentation. NumPy is a declared core dependency; PyTorch and TensorFlow are optional dependencies installable through package extras. The repository includes tests for HDMR, EMPR, backend behavior, and metrics. The GitHub Actions workflow runs NumPy test jobs on Python 3.10, 3.11, and 3.12, followed by an all-backend (PyTorch and TensorFlow) test job on Python 3.11 that produces an XML coverage artifact; all jobs pass for release 1.0.1. The suite contains 95 tests: 57 backend-independent tests and 19 tests each that require PyTorch or TensorFlow. Because the CUDA-enabled PyTorch and TensorFlow packages were installed in separate environments (Section~\ref{subsec:environment}), we executed the suite separately in a PyTorch environment and in a TensorFlow environment and combined the two coverage data files (Section~\ref{subsec:agreement_results}).

For reproducibility, the measurements reported in this manuscript were obtained at repository commit \href{https://github.com/hdmrlib/HDMRLib/commit/1566d5012bb0e06de447beb1fca16c780f0766fb}{\texttt{1566d5012bb0}} (5 November 2026). The software is released as version 1.0.1 (commit \href{https://github.com/hdmrlib/HDMRLib/commit/556045ae85def0bf84ec72a7d8b2fcde1e532877}{\texttt{556045ae85de}}), available from GitHub and PyPI. Relative to the evaluated commit, this release only corrects the backend-internal \texttt{calculate\_mse} helpers, reconciles the version identifiers, and updates the supported Python versions and continuous-integration configuration. The decomposition and reconstruction implementations remain unchanged in release 1.0.1, which passes the updated continuous-integration tests. The numerical and performance measurements reported in this article refer to the evaluated repository snapshot.

\section{Evaluation Design and Reproducibility}\label{sec:method}
\subsection{Evaluation questions and numerical measures}
The evaluation is restricted to two questions that directly test the software contribution. \textbf{RQ1 (numerical agreement):} for identical input arrays and matching algorithm settings, do NumPy, PyTorch, and TensorFlow return consistent reconstructions? \textbf{RQ2 (runtime and memory scaling):} how do execution time and peak memory vary with tensor volume and tensor order for the reported backends and devices? Both questions compare implementations of the same method. Sections~4.3 and~5.1 address RQ1; Sections~4.4, 4.5, 5.2 and~5.3 address RQ2.

For RQ1, let $\widehat{\mathcal{X}}^{(q)}_{b}$
be an order-$q$ reconstruction produced by
backend $b$, and let $N$ denote NumPy.
We report the maximum absolute discrepancy
and the relative Frobenius-norm discrepancy:

\begin{equation}\label{eq:backend_agreement}
\Delta_{\infty}(b,q)=\max_{\boldsymbol{i}}
\left|\widehat{\mathcal{X}}^{(q)}_{b,\boldsymbol{i}}
-\widehat{\mathcal{X}}^{(q)}_{N,\boldsymbol{i}}\right|,
\qquad
\Delta_{\mathrm{rel}}(b,q)=
\frac{\left\|\widehat{\mathcal{X}}^{(q)}_b
-\widehat{\mathcal{X}}^{(q)}_N\right\|_F}
{\max\!\left(\left\|\widehat{\mathcal{X}}^{(q)}_N
\right\|_F,\epsilon\right)}.
\end{equation}

Here, $\epsilon$ denotes the smallest positive
normalized double-precision floating-point value,
implemented as
\texttt{np.finfo(np.float64).tiny},
to prevent division by zero in the
relative-error calculation.

The reconstruction error against the input is
computed using the conventional mean squared error
$\mathrm{MSE}(\mathcal{X},\widehat{\mathcal{X}})
=|\mathcal{X}|^{-1}\sum_{\boldsymbol{i}}
(\mathcal{X}_{\boldsymbol{i}}
-\widehat{\mathcal{X}}_{\boldsymbol{i}})^2$.
The public \texttt{mean\_squared\_error} utility
computes this quantity. It is distinct from the
relative Frobenius-norm discrepancy used to assess
cross-backend agreement in RQ1.

\subsection{Test environment}\label{subsec:environment}
Unless stated otherwise, all measurements were obtained on one workstation with an AMD Ryzen~7 7800X3D CPU (8 cores, 16 threads) and a single NVIDIA GeForce RTX~4090 GPU (24\,GB), running Ubuntu~24.04 under WSL2 (Linux kernel 6.18, NVIDIA driver 610.88) with 15\,GB of memory available to Linux. HDMRLib was installed from commit \texttt{1566d5012bb0} with Python~3.12.3 and NumPy~2.5.5. Because pip did not resolve \texttt{tensorflow[and-cuda]} and \texttt{torch} together in reasonable time (it backtracked through many pinned CUDA wheel versions), we used two virtual environments that differ only in the optional backend: PyTorch~2.15.0 (CUDA~13.2 build) and TensorFlow~2.21.0 (CUDA~12.5.1 build). NumPy CPU runs used the PyTorch environment.

We distinguish five backend--device \emph{configurations}: NumPy CPU, PyTorch CPU, PyTorch GPU, TensorFlow CPU and TensorFlow GPU. Each configuration ran in its own Python process. The PyTorch adapter selects CUDA whenever a device is visible, so CPU configurations of PyTorch and TensorFlow were obtained by hiding the GPU (\texttt{CUDA\_VISIBLE\_DEVICES=""}) before import; no library code was modified. After model construction, every run asserted that the stored input tensor resided on the intended device (e.g.\ \texttt{cuda:0} or \texttt{/device:GPU:0}). CPU configurations used eight intra-operation threads.

\subsection{Cross-backend verification protocol}
The agreement protocol uses seeded, dense, positive \texttt{float64} tensors of shapes $(6,7,8)$, $(3,4,5,6)$ and $(4,5,3,6,4)$. For each shape we constructed nine model variants: HDMR with uniform (\texttt{avg}) or Chebyshev-derived weights, each combined with unit, DAS or seeded custom supports, and EMPR with unit, DAS or custom supports. Gaussian weights were excluded because they are drawn independently by each backend's random-number generator. Every model was reconstructed at orders $q\in\{1,2,d\}$, giving 81 reconstructions per configuration (54 HDMR and 27 EMPR), and all $2^d$ stored components were also compared. Results were converted to NumPy arrays and compared with the NumPy CPU reference using Eq.~\eqref{eq:backend_agreement}; component discrepancies use the same relative Frobenius measure. We used a prespecified relative tolerance of $10^{-8}$ for regression checking.

A separate analytical check constructed additive tensors and tensors with at most pairwise interactions, for which HDMR and EMPR reconstructions with unit supports at order one or two, respectively, should be exact within floating-point error, together with general random tensors checked at full order $q=d$. These checks used shapes $(6,7,8)$ and $(3,4,5,6)$ and were executed in all five configurations (60 method--shape--input--configuration combinations). As a negative control, the reconstruction one order below the exact order was also recorded and is expected to be inexact. The scripts \path{agreement_worker.py} and \path{compare_agreement.py} write per-case CSV files containing method, weights, supports, shape, order, configuration, $\Delta_{\infty}$ and $\Delta_{\mathrm{rel}}$.

\subsection{Synchronized single-GPU timing protocol}\label{subsec:gpu_protocol}
The timing study measures the same five configurations on the workstation of Section~\ref{subsec:environment}. The workload families comprise (i) third-order tensors $n^3$ with $n\in\{100,200,300,400,500\}$; and (ii) tensors $40^d$ with $d\in\{3,4,5\}$, together with $50^3$ and $50^4$ as additional workloads with a fixed mode length. An additional large workload, $50^5$ (approximately 2.5\,GB of input data), was measured only on the GPU configurations because its eagerly constructed component hierarchy exceeds the host memory available to the CPU configurations. Inputs are seeded uniform \texttt{float64} arrays; both methods use unit supports, HDMR uses uniform weights, and \texttt{order=2}.

Each repetition constructs a new model and records three phases, each terminated by an explicit device synchronization (\path{torch.cuda.synchronize()} or \path{tf.test.experimental.sync_devices()}): \emph{initialization} (the constructor, including \texttt{float64} conversion, host-to-device copy and eager component construction), \emph{reconstruction} (\texttt{reconstruct(order=2)}), and \emph{device-to-host} conversion of the reconstruction to a NumPy array. Their sum is the end-to-end time; input generation is excluded. For each workload we discarded three warm-up repetitions and recorded ten. The script would have switched to one warm-up and five recorded repetitions if the first warm-up exceeded 20 s, but this rule was never triggered (the longest first warm-up was 15.6 s). We report the median with interquartile range, peak GPU memory allocated by the framework (\texttt{torch.cuda.max\_memory\_allocated} or TensorFlow's \texttt{get\_memory\_info} peak) and the peak resident memory of the host process. The Frobenius norm of each reconstruction was compared with the NumPy CPU value as a correctness fingerprint for these larger workloads. The workstation was otherwise lightly loaded, and its GPU also drove the desktop display; timings are therefore single-node observations, not controlled HPC measurements.

\subsection{Independent CPU timing control}
Before the workstation study, we ran a small CPU-only timing check of the same commit on a second machine: a Linux container hosted on an AMD EPYC 9V74 processor (five visible virtual CPUs),
with Python 3.13.5, NumPy 2.3.5, and PyTorch 2.10.0+cpu. Each backend ran in
a separate Python process with two BLAS/OpenMP threads. The test used seeded
\texttt{float64} tensors of shapes $(12,12,12)$, $(20,20,20)$, and
$(16,16,16,16)$; both HDMR and EMPR used unit supports, while HDMR used
uniform weights. For each configuration, we discarded three warm-up runs and
recorded ten repetitions using \texttt{time.perf\_counter()}. Tensor
construction and conversion to the backend, together with eager component
construction, were included in the separately measured \emph{initialization}
phase; \texttt{reconstruct(order=2)} was measured in a second phase. Input
random-number generation was excluded. Raw per-trial observations and process
metadata are preserved in companion CSV and JSON files. These trials were
performed without a GPU and serve as an independent, small-tensor CPU control
rather than a direct cross-machine speedup comparison.

\section{Results}\label{sec:results}
\subsection{Backend agreement and analytical reconstruction}\label{subsec:agreement_results}
All four non-reference configurations reproduced the NumPy CPU
reconstructions within the prespecified relative tolerance of $10^{-8}$ in
all 81 cases (324 comparisons in total); the agreement is at the level of double-precision roundoff: the maximum relative discrepancies range from $1.1\times10^{-15}$ to $1.5\times10^{-15}$ (Table~\ref{tab:backend_agreement}),
and the GPU configurations agree with NumPy as closely as their CPU counterparts. Across the 2016 component comparisons, the largest relative component discrepancy was $6.6\times10^{-14}$; the largest
absolute component discrepancy was $6.7\times10^{-16}$, and the larger
relative values occur for small-norm first-order components. An earlier run
on the second machine (Section~4.5; NumPy~2.3.5, PyTorch~2.10.0, CPU only, 16 reconstruction comparisons) gave consistent NumPy--PyTorch discrepancies below
$7.5\times10^{-16}$.

\begin{table}[htbp]
\centering\normalsize
\setlength{\tabcolsep}{3pt}
\caption{Measured \texttt{float64} agreement of each configuration with the
NumPy CPU reference. Maxima are taken over 54 HDMR and 27 EMPR
reconstructions (three shapes, orders $q\in\{1,2,d\}$, uniform or
Chebyshev-derived weights for HDMR, and unit, DAS or custom supports), and
over 336 HDMR and 168 EMPR stored components.}
\label{tab:backend_agreement}
\begin{tabular}{llrccc}
\toprule
Configuration & Method & Passed & $\max\Delta_{\infty}$ & $\max\Delta_{\mathrm{rel}}$ & \shortstack{max component\\$\Delta_{\mathrm{rel}}$}\\
\midrule
PyTorch CPU    & HDMR & 54/54 & $5.1\times10^{-15}$ & $1.3\times10^{-15}$ & $3.5\times10^{-14}$\\
               & EMPR & 27/27 & $3.6\times10^{-15}$ & $1.2\times10^{-15}$ & $4.6\times10^{-14}$\\
PyTorch GPU    & HDMR & 54/54 & $4.9\times10^{-15}$ & $1.5\times10^{-15}$ & $5.1\times10^{-14}$\\
               & EMPR & 27/27 & $3.0\times10^{-15}$ & $1.2\times10^{-15}$ & $6.6\times10^{-14}$\\
TensorFlow CPU & HDMR & 54/54 & $3.6\times10^{-15}$ & $1.1\times10^{-15}$ & $3.2\times10^{-14}$\\
               & EMPR & 27/27 & $4.0\times10^{-15}$ & $1.4\times10^{-15}$ & $5.1\times10^{-14}$\\
TensorFlow GPU & HDMR & 54/54 & $4.9\times10^{-15}$ & $1.5\times10^{-15}$ & $2.7\times10^{-14}$\\
               & EMPR & 27/27 & $3.0\times10^{-15}$ & $1.2\times10^{-15}$ & $5.3\times10^{-14}$\\
\bottomrule
\end{tabular}
\end{table}

The analytical reconstruction check covered additive tensors at $q=1$,
tensors with up to pairwise interactions at $q=2$, and random tensors at full
order $q=d$, on three- and four-mode arrays with unit supports. All 60 method--shape--input--configuration combinations satisfied a relative reconstruction error below $10^{-10}$; the largest observed value was
$3.8\times10^{-16}$. In the negative control, reconstructions one order below
the exact order had relative errors of at least $0.28$, confirming that the
checks discriminate between exact and truncated representations. 

Finally, the repository's own test suite passed in both environments with
no failures: 76 passed and 19 skipped tests in each, where the skipped tests
are those of the backend absent from that environment. Taken together, all
95 tests executed and passed at least once. Coverage measured in either
environment alone was 69--70\% (statements and branches), because the module of the missing backend is never executed. After combining both
coverage data files, statement coverage of the \texttt{hdmrlib} package was
100\% (867 of 867 statements) and combined statement-and-branch coverage was
99\% overall (425 of 436 branches covered, together with all 867 statements).

\subsection{Independent CPU timing control}
Table~\ref{tab:cpu-control} summarizes the CPU timing measurements on the
second machine (AMD EPYC container).
All 120 recorded repetitions completed and produced finite reconstruction
outputs. For these small tensors, PyTorch on CPU was slower than NumPy
in five of the six cases and comparable in the sixth ($16^4$, EMPR). Backend overhead is therefore visible even for small CPU workloads. These timings come from one shared CPU environment and do not rank the frameworks in general.
\begin{table}[htbp]
\centering\normalsize
\caption{Independent CPU-only end-to-end timing control, milliseconds, for
\texttt{order=2}. Entries give median [25th, 75th percentile] over ten
recorded repetitions following three warm-ups. These independent small-tensor
CPU timings are not directly comparable to the larger workstation workloads.}
\label{tab:cpu-control}
\begin{tabular}{llcc}
\toprule
Method & Shape & NumPy CPU & PyTorch CPU \\
\midrule
HDMR & $12^3$ & 0.422 [0.410, 0.431] & 0.829 [0.800, 0.865] \\
HDMR & $20^3$ & 0.520 [0.498, 0.571] & 1.002 [0.945, 1.115] \\
HDMR & $16^4$ & 4.309 [4.042, 4.430] & 5.364 [5.343, 5.433] \\
EMPR & $12^3$ & 0.344 [0.324, 0.412] & 0.805 [0.791, 0.847] \\
EMPR & $20^3$ & 0.493 [0.441, 0.530] & 0.913 [0.877, 0.984] \\
EMPR & $16^4$ & 4.206 [4.082, 4.317] & 4.259 [4.113, 4.356] \\
\bottomrule
\end{tabular}
\end{table}

\subsection{Synchronized single-GPU timing}\label{subsec:gpu_results}
\begin{figure}[!ht]
    \centering
    \includegraphics[width=0.94\linewidth]{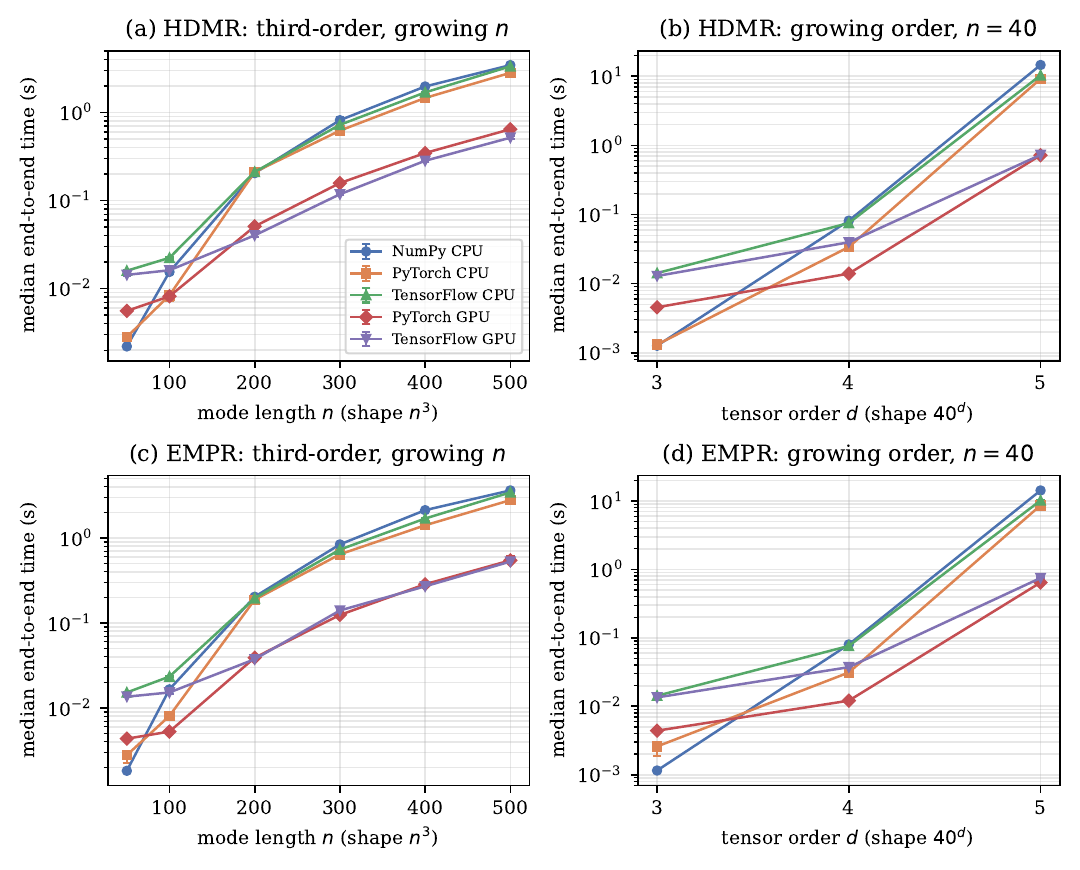}
    \caption{Synchronized end-to-end time (initialization, reconstruction at
    \texttt{order=2} and device-to-host conversion) on one workstation with
    an AMD Ryzen~7 7800X3D CPU and one RTX~4090 GPU. (a,c) Third-order
    tensors $n^3$; (b,d) tensors $40^d$. Markers show medians of ten
    repetitions after three warm-ups; error bars show the interquartile range
    and are mostly smaller than the markers. Logarithmic time axes.}
    \label{fig:gpu-timing}
\end{figure}

All 104 workload--method--configuration runs of
Section~\ref{subsec:gpu_protocol} completed, and every run placed its tensors
on the intended device. The Frobenius norms of the reconstructions agreed
with the NumPy CPU value (or, for $50^5$, with PyTorch GPU) within
$1.8\times10^{-15}$ relative difference. These norm-based fingerprints
provide a computational consistency check for the larger workloads,
not a full element-wise equality test; the latter was performed for
the smaller RQ1 test tensors. Figure~\ref{fig:gpu-timing} shows the median
end-to-end times; Table~\ref{tab:gpu-timing} lists selected EMPR values, and
the HDMR results follow the same pattern.

\begin{table}[htbp]
\centering\normalsize
\setlength{\tabcolsep}{3pt}
\caption{Synchronized EMPR end-to-end times in seconds (median of ten
repetitions; \texttt{float64}, unit supports, \texttt{order=2}). The last
column gives the NumPy CPU time divided by the faster GPU configuration.
$50^5$ was measured on GPU only because of host-memory limits.}
\label{tab:gpu-timing}
\begin{tabular}{lrrrrrr}
\toprule
Shape & \shortstack{NumPy\\CPU} & \shortstack{PyTorch\\CPU} & \shortstack{TF\\CPU} & \shortstack{PyTorch\\GPU} & \shortstack{TF\\GPU} & \shortstack{NumPy/\\GPU}\\
\midrule
$50^3$  & 0.0018 & 0.0028 & 0.0152 & 0.0044 & 0.0136 & 0.4\\
$100^3$ & 0.0166 & 0.0081 & 0.0234 & 0.0053 & 0.0152 & 3.1\\
$500^3$ & 3.632  & 2.790  & 3.440  & 0.546  & 0.528  & 6.9\\
$50^4$  & 0.281  & 0.257  & 0.249  & 0.037  & 0.051  & 7.6\\
$40^5$  & 14.277 & 8.641  & 10.175 & 0.644  & 0.750  & 22.2\\
$50^5$  & --     & --     & --     & 2.356  & 2.812  & --\\
\bottomrule
\end{tabular}
\end{table}

Three results matter for users. First, the choice of device mattered
far more than the choice of backend. On the CPU, PyTorch ran at 0.9--2.6 times the speed of NumPy for workloads of at least
$100^3$ (faster in all but two HDMR cases), and TensorFlow at 0.7--1.4 times;
for the smallest tensors ($\le 50^3$) NumPy was fastest, and TensorFlow
incurred a fixed overhead of about 10--13\,ms per model in both of its
configurations. GPU
execution reduced end-to-end time by factors of approximately 4--8 for third-order tensors
of $200^3$ to $500^3$ and approximately 20--22 for $40^5$, but was slower than NumPy CPU
for tensors of $50^3$ and below.

Second, the phases contribute differently on each device
(GPU values in Table~\ref{tab:gpu-phases}; CPU values in the reproducibility dataset). On the CPU, eager initialization accounted for 58--78\% of end-to-end time for workloads of at least $200^3$. On the GPU,
\texttt{reconstruct(order=2)} itself was fast (0.03\,s for $500^3$), and the
conversion of the full reconstruction back to a host array accounted for
41--68\% of the PyTorch GPU time for workloads of at least $400^3$ and for
the fifth-order tensors; TensorFlow's conversion was faster, but its
initialization was slower. Workflows that keep reconstructions on the device, or that
only inspect components, therefore benefit more than the end-to-end figures
suggest, whereas workflows that require NumPy output are bounded by the
transfer.

Third, memory rather than time limited the workloads that could be run.
Peak GPU allocation was 4--6 times the input size (e.g.\ 9.6\,GiB for PyTorch
and 14.2\,GiB for TensorFlow at $50^5$, with a 2.3\,GiB input), and peak host
resident memory of the CPU configurations, including interpreter and
framework overhead, reached 5.7 (NumPy) and 10.0 (TensorFlow) times the
input size at $500^3$. This is consistent with the
eager construction of the full $2^d$-component hierarchy described in
Section~\ref{sec:implementation}, and it is why $50^5$ could not be
evaluated on the CPU with 15\,GB of memory.

\begin{table}[htbp]
\centering\normalsize
\setlength{\tabcolsep}{3pt}
\caption{Phase breakdown (median seconds) and peak GPU memory for the GPU
configurations, EMPR. Abbreviations: Init., initialization; Recon., reconstruction; D2H, device-to-host copy. Input sizes: $500^3$ 0.93\,GiB, $40^5$ 0.76\,GiB,
$50^5$ 2.33\,GiB.}
\label{tab:gpu-phases}
\begin{tabular}{llrrrrr}
\toprule
Shape & Config. & Init. & Recon. & D2H & Total & \shortstack{Peak GPU\\(GiB)}\\
\midrule
$500^3$ & PyTorch GPU & 0.146 & 0.030 & 0.368 & 0.546 & 3.7\\
        & TF GPU      & 0.349 & 0.036 & 0.142 & 0.528 & 5.7\\
$40^5$  & PyTorch GPU & 0.274 & 0.055 & 0.309 & 0.644 & 3.2\\
        & TF GPU      & 0.537 & 0.082 & 0.117 & 0.750 & 4.7\\
$50^5$  & PyTorch GPU & 1.051 & 0.171 & 1.117 & 2.356 & 9.6\\
        & TF GPU      & 2.048 & 0.250 & 0.515 & 2.812 & 14.2\\
\bottomrule
\end{tabular}
\end{table}

\section{Discussion: Engineering Trade-offs and Lessons}\label{sec:discussion}
The common API allows users to select among NumPy, PyTorch, and TensorFlow without changing the high-level HDMR or EMPR workflow. However, execution and memory placement remain backend dependent. The implementations operate internally in double precision; the results should not be generalized to other precision regimes.

A central scalability limitation is the eager construction of the full component hierarchy during object initialization. The requested reconstruction order changes the components assembled in the approximation, but does not avoid constructing higher-order components. The synchronized measurements quantify this cost: initialization dominated CPU time, and peak memory of four to ten times the input size, rather than run time, determined the largest workload that fitted on either device. An order-restricted or lazy construction could reduce both; quantifying this gain is left to future work. Backend selection is process-global rather than instance-local, which also constrains concurrent use of multiple numerical frameworks in one process.

The measurements also give practical guidance on device choice. GPU execution was beneficial only above the smallest workload sizes in the tested configurations, and for large tensors the final device-to-host conversion of a dense reconstruction cost more than the reconstruction itself. The existing \texttt{reconstruct()} method already
returns backend-native tensors, allowing GPU-based
workflows to retain reconstruction outputs on the
device without an additional host transfer.
A future slice-based reconstruction interface
could further reduce memory and transfer
requirements. A further deployment lesson concerns packaging: the GPU-enabled framework installations were placed in separate environments after the combined dependency resolver took excessive time in our setup; this was a local workaround, not evidence of a general incompatibility.

The timing protocol itself was shaped by an earlier experience. During development, preliminary timings of a prototype EMPR implementation were collected on an accelerated node of the MareNostrum 5 supercomputer. These runs reported unusually small PyTorch GPU execution times relative to the corresponding NumPy CPU measurements. However, the original timing implementation and device synchronization boundaries could not be independently verified from the archived records. As asynchronous GPU execution may have contributed to these discrepancies, we excluded the preliminary measurements from the quantitative evaluation and adopted the synchronized, phase-level protocol of Section~\ref{subsec:gpu_protocol}.

The five-configuration verification shows agreement at double-precision roundoff levels for the specified inputs and supports the claim that the three backends implement the same computation on both device types. The current public \texttt{sensitivity\_analysis} utility reports norm-based component-effect diagnostics. Without appropriate orthogonality, normalization and measure assumptions, those diagnostics must not be interpreted as Sobol variance-based sensitivity indices. The backend-internal \texttt{calculate\_mse} helpers, which did not compute the conventional mean squared error at the evaluated commit, delegate to \texttt{hdmrlib.metrics.mean\_squared\_error} in release 1.0.1 and are covered by regression tests. 

\section{Threats to Validity}
\textbf{Numerical validity.} Five-configuration agreement and analytical reconstructions are evidence of consistent implementations on the tested inputs, weights and supports; they do not establish correctness for arbitrary supports or tensors, behavior in reduced precision, or statistical validity of sensitivity indices. Gaussian weights were not compared because each backend draws them independently.

\textbf{Performance validity.} The synchronized study used one consumer workstation under WSL2 whose GPU also drove the display, and the PyTorch and TensorFlow builds used different CUDA versions; absolute times will differ on other hardware, drivers and framework versions. In particular, the consumer RTX~4090 has different double-precision throughput and memory characteristics from data-center GPUs, and the measured gains cannot be extrapolated to other GPU models without new experiments. The inputs were limited by 15\,GB of host memory, restricting the CPU comparisons to at most $500^3$ in the third-order sweep and excluding $50^5$ from CPU timings. The GPU-only $50^5$ workload has no matched NumPy CPU speedup estimate. The results do not establish multi-GPU or HPC scaling, or performance on other GPU architectures.

\textbf{Generalizability.} Dense synthetic tensors on a single workstation do not represent sparse arrays, distributed workloads or arbitrary scientific applications. The scope of this evaluation is the library implementation and observed backend behavior under the specified workloads.

\section{Conclusion}
HDMRLib provides a common Python interface to tensor-oriented HDMR and EMPR decomposition, component inspection, and lower-order reconstruction using NumPy, PyTorch and TensorFlow. The three backends are implemented separately behind this single front-end API.
However, eager component construction and
process-global backend selection introduce
computational and usability trade-offs.

This article documents those implementation choices and evaluates them on five backend--device configurations. PyTorch and TensorFlow on both CPU and GPU reproduce the NumPy CPU reference reconstructions and components to within double-precision roundoff for the tested inputs, and the repository tests cover every statement of the package when both optional backends are exercised. Synchronized single-GPU measurements show end-to-end gains over NumPy CPU of approximately 4--8 times for third-order tensors ($200^3$--$500^3$) and 20--22 times for $40^5$, with host transfer and eager-construction memory as the main limits. Future work may investigate order-aware or lazy component construction, slice-based reconstruction, per-model backend and device selection, and rigorously defined sensitivity measures.

\section*{Acknowledgments}
Preliminary experiments during the development of HDMRLib were performed using the EuroHPC Joint Undertaking (EuroHPC JU) supercomputer MareNostrum~5, hosted by the Barcelona Supercomputing Center (BSC). Access to MareNostrum~5 was provided through a national access call coordinated by the Scientific and Technological Research Council of T\"urkiye (T\"UB\.ITAK). We gratefully acknowledge BSC, T\"UB\.ITAK and the EuroHPC JU for providing access to these resources and supporting this research.

\section*{Funding information}
The authors received no specific funding for this work.

\section*{Conflict of Interest}

The authors declare no conflicts of interest.

\section*{Data availability statement}
The source code evaluated in this article is openly available under the MIT license
at \repo, with the exact tested revision identified by commit
\href{https://github.com/hdmrlib/HDMRLib/commit/1566d5012bb0e06de447beb1fca16c780f0766fb}
{\texttt{1566d5012bb0}}. Release 1.0.1, which differs from the evaluated commit only as described in Section~\ref{sec:implementation}, is available at \url{https://github.com/hdmrlib/HDMRLib/releases/tag/v1.0.1} and from PyPI. The reproducibility dataset comprises the numerical agreement and analytical-check outputs, scripts for the five backend--device
configurations, repository test and combined coverage reports, trial-level
synchronized timing records with environment metadata, the plotting scripts
for Fig.~\ref{fig:gpu-timing}, and the independent AMD EPYC CPU control results.
The complete reproducibility dataset is publicly available from Zenodo,
version 1.0, under the CC BY 4.0 license
\citep{hdmrlib_verification_dataset_2026}:
\url{https://doi.org/10.5281/zenodo.24561561}.

\section*{Author contributions}
\textbf{Pinar Yalcin Guler, Bugra Eyidogan, Muhammed Enis Sen:} Conceptualization, Methodology, Software, Validation, Formal analysis, Investigation, Data curation, Visualization, Writing -- original draft.\\
\textbf{Suha Tuna:} Supervision, Project administration, Writing -- review \& editing.\\
All authors reviewed and approved the final manuscript.

\bibliographystyle{unsrtnat}
\bibliography{references}

\appendix
\numberwithin{equation}{section}
\section{Mathematical Formulation}
\label{app:math_form}

\subsection*{A.1. High Dimensional Model Representation}

For an $n$-dimensional tensor $\mathcal{H}$ of size $k_1 \times \dots \times k_n$, 
the HDMR expansion of $\mathcal{H}$ can be expressed as,

\begin{equation} \label{eq:HDMR_tensor}
\begin{split}
        \mathcal{H} 
        = \; &h_0 \;\Bigg[\;\bigotimes_{i=1}^{n} \big(\mathbf{w}_i * \mathbf{s}_i\big)\;\Bigg]
        \;+\; \sum_{i=1}^{n} \; \mathbf{h}_i \;\otimes\; 
            \Bigg[\;\bigotimes_{\substack{j=1\\ j\neq i}}^{n} \big(\mathbf{w}_j * \mathbf{s}_j\big)\;\Bigg] 
        \;\\ &+\; \sum_{\substack{i,j=1\\ i<j}}^{n} \; \mathbf{h}_{i,j} \;\otimes\; 
            \Bigg[\;\bigotimes_{\substack{r=1\\ r\neq i,j}}^{n} \big(\mathbf{w}_r * \mathbf{s}_r\big)\;\Bigg]
        \;+\; \cdots \;+\; \mathbf{h}_{1,2,\dots,n}
\end{split}
\end{equation}
where $\otimes$ denotes the tensor outer product and $*$ denotes the Hadamard (elementwise) product. The vectors $\mathbf{w}_i \in \mathbb{R}^{k_i}$ are the \emph{weight vectors}, normalized such that $\|\mathbf{w}_i\|_1 = 1$, while $\mathbf{s}_i \in \mathbb{R}^{k_i}$ are the \emph{support vectors} that provide reference information for the corresponding dimension. 

Each hierarchical component carries a distinct interpretive role. The zeroth-order term ($h_0$) represents the baseline response, independent of variable interactions. The first-order components ($\mathbf{h}_i$) isolate the independent contribution of each variable, effectively marginalized over all others. The second-order terms ($\mathbf{h}_{i,j}$) and higher capture the pairwise and multivariate interactions that nonlinear systems exhibit. By constructing these components via weight–support pairs $(\mathbf{w}_i, \mathbf{s}_i)$, the decomposition reduces dimensional complexity while preserving the semantic structure of the data. This allows HDMRLib to perform interpretable feature extraction by simply truncating the expansion at lower orders to filter noise while retaining dominant physical dependencies.

\subsection*{A.2. Enhanced Multivariance Products Representation}
EMPR refines this structure by replacing weight–support pairs with optimized supports to better capture non-linear residuals. The representation follows a similar structure but focuses on the direct optimization of the support vectors $\mathbf{s}_i$:
\begin{equation} \label{eq:EMPR_tensor} 
\begin{split} 
        \mathcal{H} 
        = \; &h_0 \;\Bigg[\;\bigotimes_{i=1}^{n} \big(w_i \cdot \mathbf{s}_i\big)\;\Bigg]
        \;+\; \sum_{i=1}^{n} \; \mathbf{h}_i \;\otimes\; 
            \Bigg[\;\bigotimes_{\substack{j=1\\ j\neq i}}^{n} \big(w_j \cdot \mathbf{s}_j\big)\;\Bigg] 
        \;\\ &+\; \sum_{\substack{i,j=1\\ i<j}}^{n} \; \mathbf{h}_{i,j} \;\otimes\; 
            \Bigg[\;\bigotimes_{\substack{r=1\\ r\neq i,j}}^{n} \big(w_r \cdot \mathbf{s}_r\big)\;\Bigg]
        \;+\; \cdots \;+\; \mathbf{h}_{1,2,\dots,n}
\end{split}
\end{equation}
where the weight terms $w_i$ denote scalar components, chosen as $w_i=1/k_i$. This allows EMPR to effectively absorb the weighting influence into the support vectors, enabling more direct optimization of the hierarchical components $\mathbf{h}$ to minimize residual error and ensuring high fidelity even in strongly coupled, nonlinear systems.

\subsection*{A.3. Weight and Support Vector Initialization}

The initialization of weight and support vectors determines the mathematical perspective from which the high dimensional manifold is decomposed. In the standard HDMR formulation, \texttt{HDMRLib} allows users to define weight vectors through several distribution strategies. An \emph{Average} or uniform initialization provides a globally balanced view by assuming equal importance across all indices, whereas a \emph{Gaussian} approach introduces stochasticity for probing unknown systems. For tasks involving function approximation or interpolation, the library offers \emph{Chebyshev} nodes to mitigate Runge’s phenomenon and ensure stability at the boundaries.

For both HDMR and EMPR, these initializations provide the foundational starting point for the learning process, where optimal support vectors are essential to minimizing residual error. Users can initialize supports using \emph{Directionally Averaged Supports (DAS)}, which computes the mean of the data across modes to establish a physically grounded reference frame. Alternatively, a \emph{Ones} initialization provides a rigid baseline for more generalized decompositions. By allowing for \emph{custom} initializations, \texttt{HDMRLib} enables researchers to embed domain-specific knowledge, such as physical constraints or prior statistical distributions, directly into the decomposition pipeline.

\section{Implementation Details for Reproduction}

The reproducibility dataset contains setup scripts for the two environments, the measurement scripts and all raw outputs. On a Linux (or WSL2) machine with an NVIDIA GPU, the complete evaluation is reproduced by:
\begin{lstlisting}[language=bash]
bash scripts/setup_torch_env.sh      # HDMRLib @1566d50 + PyTorch (CUDA)
bash scripts/setup_tf_env.sh         # HDMRLib @1566d50 + TensorFlow (CUDA)
bash scripts/run_agreement.sh results/agreement     # RQ1 + analytic checks
bash scripts/run_repo_tests.sh torch results/tests  # repository test suite
bash scripts/run_repo_tests.sh tf    results/tests
bash scripts/combine_coverage.sh results/tests      # combined coverage
bash scripts/run_benchmarks.sh results/timing       # RQ2 timing sweep
CONFIGS="torch-gpu tf-gpu" SIZE_SHAPES= ORDER_SHAPES=50,50,50,50,50 \
  bash scripts/run_benchmarks.sh results/timing     # 50^5, GPU only
~/env_torch/bin/python scripts/summarize_timing.py --dir results/timing \
  --fig results/HDMRLib_gpu_timing_figure.pdf
\end{lstlisting}
Every run records its interpreter, library and driver versions, thread settings and tensor device in its output. The reproduced workloads are those specified in Section~\ref{subsec:gpu_protocol}; they do not cover multi-GPU scaling or performance on HPC accelerators. The scripts and recorded measurements are publicly archived with the reproducibility dataset at \url{https://doi.org/10.5281/zenodo.24561561}.

\end{document}